\documentclass[aps,twocolumn,superscriptaddress,prl,nobibnotes]{revtex4-2}

\usepackage{bm,graphicx,textcomp,amssymb,amsmath,dcolumn,xcolor}

\usepackage{booktabs} % Add this to your document preamble

\renewcommand{\Re}{\operatorname{Re}}

\newcommand{\ket}[1]{\left|#1\right>}
\newcommand{\bra}[1]{\left<#1\right|}

\newcommand{\nn}{\nonumber\\}

\newcommand{\f}[1]{\mbox{\boldmath$#1$}}
\newcommand{\fk}[1]{\mbox{\boldmath$\scriptstyle#1$}}

\newcommand{\bea}{\begin{eqnarray}}
\newcommand{\ea}{\end{eqnarray}}
\newcommand{\eea}{\end{eqnarray}}
\newcommand{\ord}{\,{\cal O}}

\usepackage{ulem}
\usepackage{float}

\begin{document}

\title{Space-time dependent correlations in electron-positron pair creation}

\author{Chen Wei}

\affiliation{Helmholtz-Zentrum Dresden-Rossendorf, 
Bautzner Landstra{\ss}e 400, 01328 Dresden, Germany,}

\affiliation{Center for Advanced Systems Understanding (CASUS), 
Untermarkt 20, 02826 Görlitz, Germany,}

\author{Christian Kohlf\"urst}

\email{c.kohlfuerst@hzdr.de}

\affiliation{Helmholtz-Zentrum Dresden-Rossendorf, 
Bautzner Landstra{\ss}e 400, 01328 Dresden, Germany,}

\author{Naser Ahmadiniaz}

\affiliation{Helmholtz-Zentrum Dresden-Rossendorf,
Bautzner Landstra{\ss}e 400, 01328 Dresden, Germany,}

\author{Friedemann Queisser}

\affiliation{Helmholtz-Zentrum Dresden-Rossendorf,
Bautzner Landstra{\ss}e 400, 01328 Dresden, Germany,}

\author{Ralf Sch\"utzhold}

\email{r.schuetzhold@hzdr.de}

\affiliation{Helmholtz-Zentrum Dresden-Rossendorf, 
Bautzner Landstra{\ss}e 400, 01328 Dresden, Germany,}

\affiliation{Institut f\"ur Theoretische Physik, 
Technische Universit\"at Dresden, 01062 Dresden, Germany.}

\date{\today}

\begin{abstract}
Via a combination of analytical and numerical methods, we  study the 
creation of electron-positron pairs by strong electromagnetic fields 
(matter from light) with special emphasis on the induced correlations 
of the charge densities at different positions. 
Our findings corroborate %support
the intuitive picture that the electrons and 
positrons emerge at a finite distance corresponding to the tunneling 
length in the non-perturbative Sauter-Schwinger regime while they 
originate from the same position in the dynamical Breit-Wheeler regime
(and intermediate distances for interpolations of them). 
\end{abstract}

\maketitle

%%%%%%%%%%%%%%%%%%%%%%%%%%%%%%%%%%%%%%%%%%%%%%%%%%%%%%%%%%%%%%%%%%%%%%%%%%%%
%%%%%%%%%%%%%%%%%%%%%%%%%%%%%%%%%%%%%%%%%%%%%%%%%%%%%%%%%%%%%%%%%%%%%%%%%%%%
\paragraph{Introduction}
%%%%%%%%%%%%%%%%%%%%%%%%%%%%%%%%%%%%%%%%%%%%%%%%%%%%%%%%%%%%%%%%%%%%%%%%%%%%
%%%%%%%%%%%%%%%%%%%%%%%%%%%%%%%%%%%%%%%%%%%%%%%%%%%%%%%%%%%%%%%%%%%%%%%%%%%%

\begin{figure}[bht]
\includegraphics[trim={6cm 8cm 5.5cm 10cm},clip,width=0.2\textwidth]{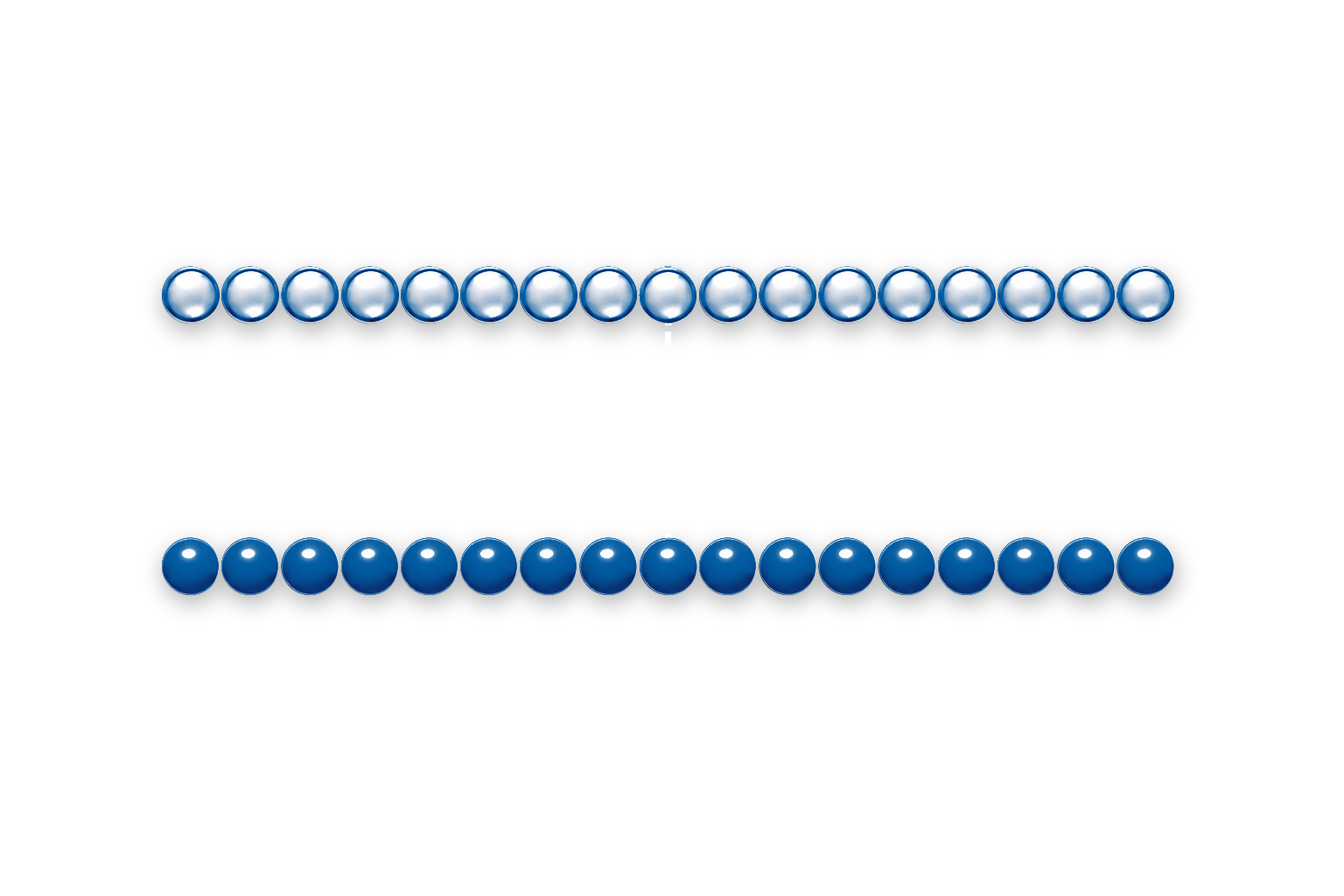}
\hspace{.2cm}
\includegraphics[trim={6cm 8cm 5.5cm 10cm},clip,width=0.2\textwidth]{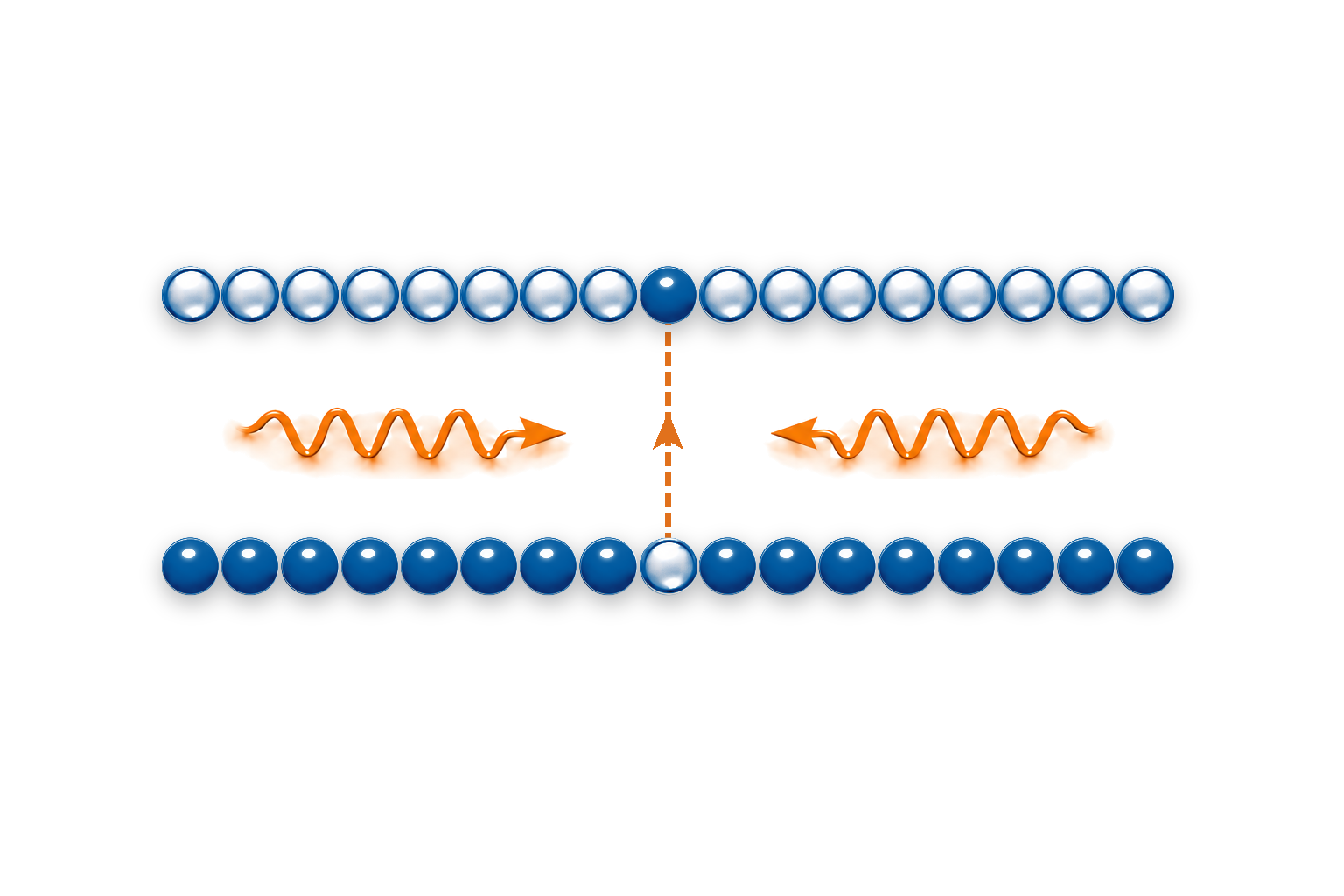}
\includegraphics[trim={6cm 6cm 5.5cm 5cm},clip,width=0.2\textwidth]{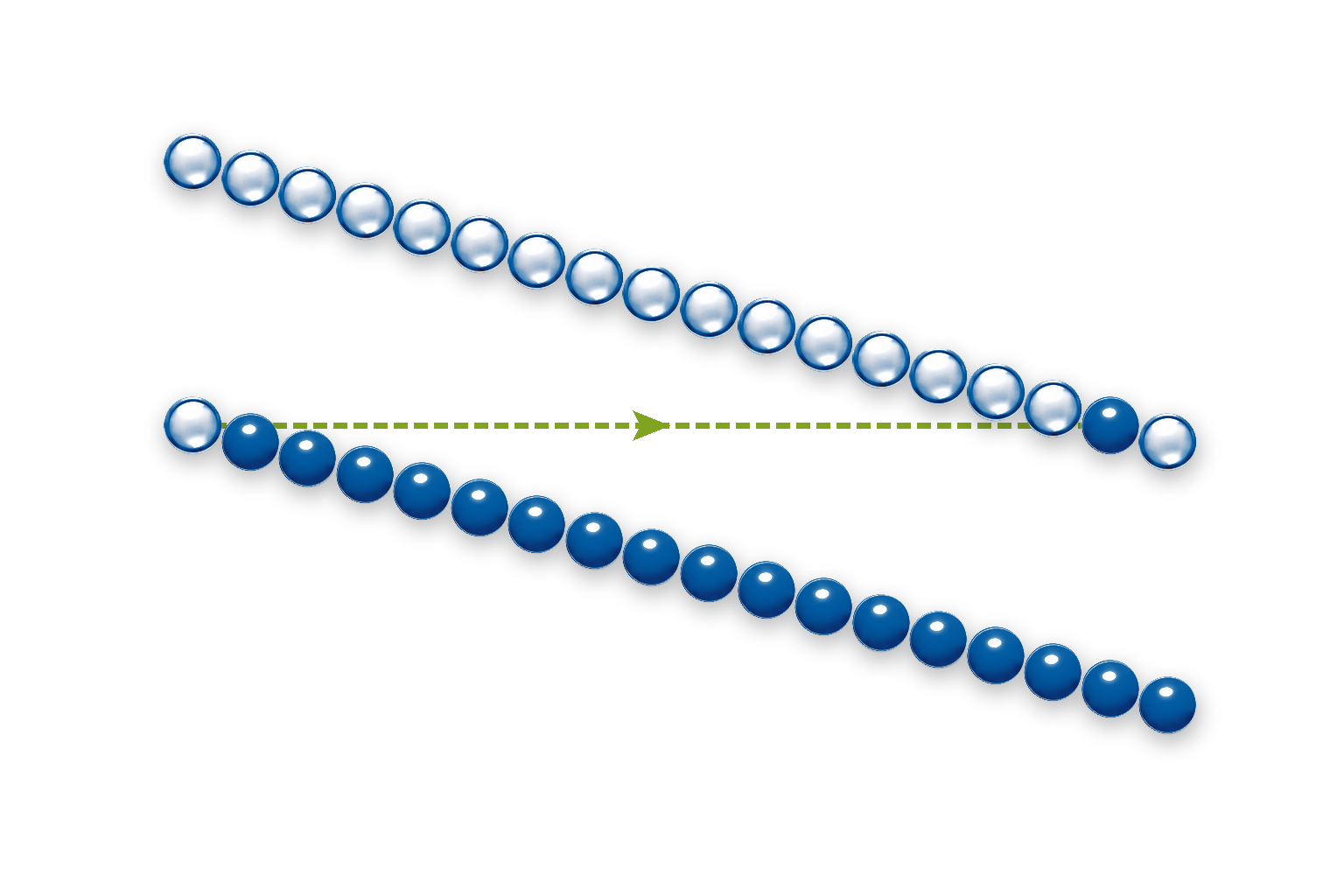}
\hspace{.2cm}
\includegraphics[trim={6cm 6cm 5.5cm 5cm},clip,width=0.2\textwidth]{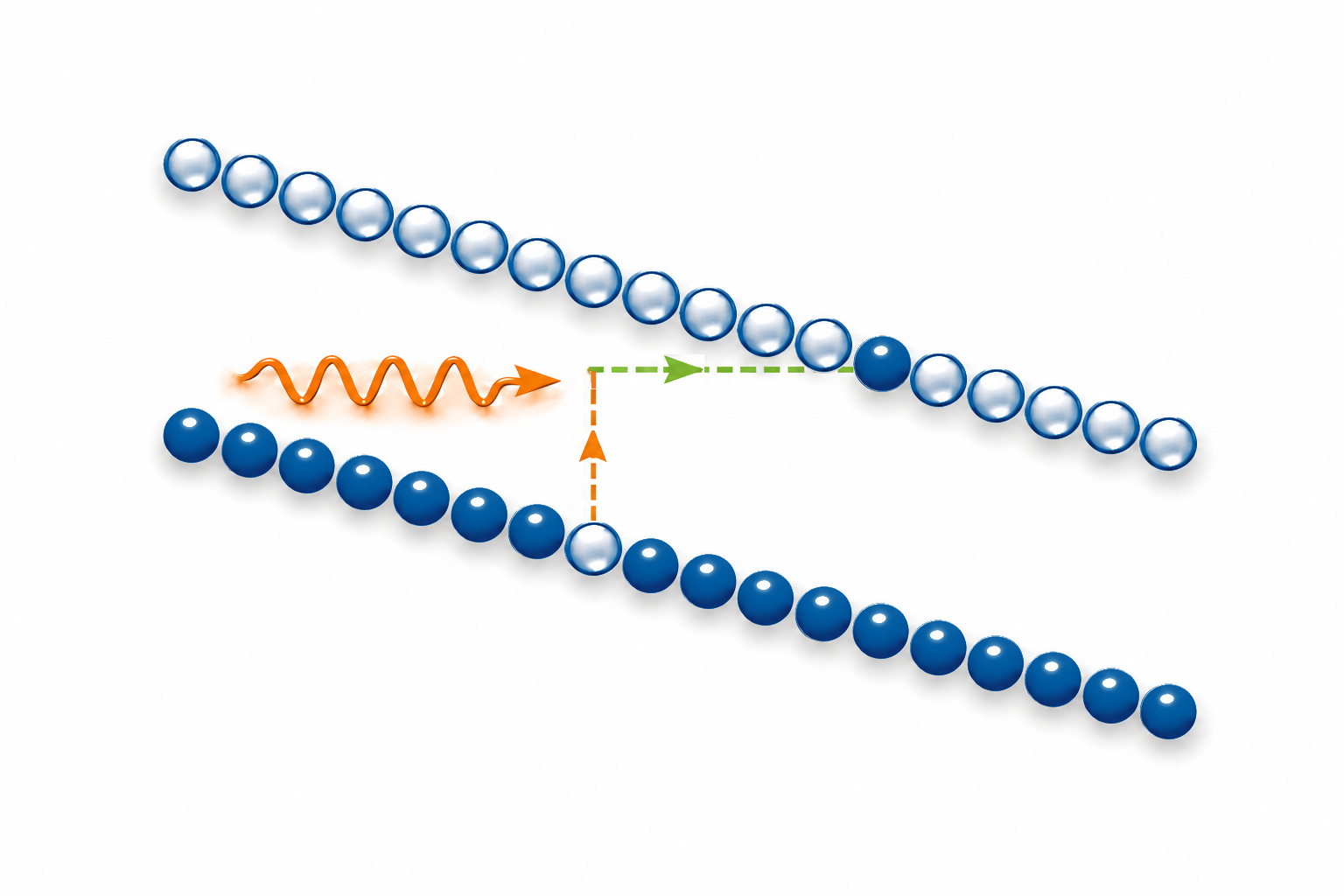}
\caption{Visualization of pair creation mechanisms in the Dirac sea
picture (top left), where the horizontal axes correspond to position 
$x$ and the vertical axes to energy. 
In the Breit-Wheeler process (top right), two or more photons
(orange wavy lines) provide enough energy to lift an electron
(dark blue spheres) from the Dirac sea up to the positive 
continuum (light blue circles). 
In the Sauter-Schwinger effect (bottom left), the Dirac sea and 
the positive
continuum are tilted by the electric field such that an electron 
can tunnel (green line) through the classical forbidden region. 
The case of dynamical assistance (bottom right) represents a 
combination of these two mechanisms.}
\label{fig:sea}
\end{figure}

One of the most fascinating phenomena in quantum electrodynamics (QED) 
is the creation of electron-positrons pairs out of the vacuum by strong 
electromagnetic fields (matter from light) 
\cite{Heisenberg:1936nmg, PhysRevD.2.1191, Kluger:1991ib, 
PhysRevD.44.1825, PhysRevD.53.7162, Alkofer:2001ik, Ringwald:2001ib, 
Kim:2000un, Bell:2008zzb, Ruf:2008ahs, Dumlu:2010ua, Heinzl:2010vg, 
Gies:2015hia, Kohlfurst:2021skr}, see also
\cite{Ritus:1985vta, DiPiazza:2011tq, Gonoskov:2013ada, Gelis:2015kya, 
Fedotov:2022ely, Schutzhold:2025qna} and references therein.
In the Dirac-sea picture \cite{Dirac:1930ek}, the two main mechanisms
\footnote{As another possibility, one should mention the Bethe-Heitler
process involving the Coulomb field of a nucleus 
\cite{Bethe:1934za, Tsai:1973py}, for example.
In this work, we focus on pure electromagnetic fields (matter from light)
in the in-channel and thus do not consider this process.}
can be visualized in the following way.
In the Breit-Wheeler process \cite{Breit:1934zz, Reiss:1962nhe, Burke:1997ew, PhysRevD.60.092004}, the fermionic sector absorbs a sufficient
number of light quanta $\hbar\omega$ (i.e., photons) in order to 
overcome the gap $2mc^2$ set by the mass $m$ of electrons/positrons 
and to lift one electron in the Dirac sea up to the positive continuum, 
leaving behind a hole, i.e., positron, see Fig.~\ref{fig:sea}.

The Sauter-Schwinger effect \cite{Sauter:1931zz, Schwinger:1951nm}, 
on the other hand, can also occur for
constant electric fields $E$ (corresponding to $\omega=0$). 
They induce a shift $qEx$ of the potential energy depending on position 
$x$ and the elementary charge $q$ and thus tilt the Dirac sea as well 
as the positive continuum, see Fig.~\ref{fig:sea}.
As a result, an electron in the Dirac sea can tunnel through the 
classically forbidden region and emerge on the positive side after 
gaining enough energy, i.a., after the tunneling length 
$2mc^2/(qE)$ \cite{Sauter:1931zz, Sauter:1932gsa}, 
see also \cite{Lebedev:1984mei}.

It is also possible to combine these two mechanisms, e.g., in the 
dynamically assisted Sauter-Schwinger effect 
\cite{PhysRevLett.101.130404, PhysRevD.80.111301}, where part of the
required energy is provided by field quanta $\hbar\omega$ and the 
rest by a reduced tunneling length.
Note that such a semi-classical picture is only adequate for field 
strengths well below 
\footnote{If the electric field reaches the Schwinger critical field 
$E_{\rm cr}$, the tunneling length $2mc^2/(qE)$ becomes comparable to 
the Compton wavelength which invalidates such a semi-classical picture.}
the Schwinger critical field 
$E_{\rm cr}=m^2c^3/(q\hbar)\approx1.3\times10^{18}~\rm V/m$, 
which is the case we consider throughout this work. 

Even though one should be very careful with such semi-classical pictures 
based on the Dirac sea, they seem to suggest that the electron and the 
positron are created at a finite distance (the tunneling length) 
in the Sauter-Schwinger case -- whereas they both emerge from the same 
position in the Breit-Wheeler scenario. 
For the dynamically assisted Sauter-Schwinger effect, one would expect 
an intermediate distance, see Fig~\ref{fig:sea}.

Motivated by this intuitive picture,
we try to gain a better understanding of pair creation and to 
tackle these questions by studying the space-time dependent 
correlation functions of the charge densities.
These quantities provide information complementary to the correlations 
of spins and momenta studied previously 
\cite{Kohlfurst:2018kxg, Torgrimsson:2025pao, Tang:2025wgm, Su:2025thh} 
and are more apt to address the questions mentioned above.

%%%%%%%%%%%%%%%%%%%%%%%%%%%%%%%%%%%%%%%%%%%%%%%%%%%%%%%%%%%%%%%%%%%%%%%%%%%%
%%%%%%%%%%%%%%%%%%%%%%%%%%%%%%%%%%%%%%%%%%%%%%%%%%%%%%%%%%%%%%%%%%%%%%%%%%%%

%%%%%%%%%%%%%%%%%%%%%%%%%%%%%%%%%%%%%%%%%%%%%%%%%%%%%%%%%%%%%%%%%%%%%%%%%%%%
%%%%%%%%%%%%%%%%%%%%%%%%%%%%%%%%%%%%%%%%%%%%%%%%%%%%%%%%%%%%%%%%%%%%%%%%%%%%
\paragraph{Furry picture}
%%%%%%%%%%%%%%%%%%%%%%%%%%%%%%%%%%%%%%%%%%%%%%%%%%%%%%%%%%%%%%%%%%%%%%%%%%%%
%%%%%%%%%%%%%%%%%%%%%%%%%%%%%%%%%%%%%%%%%%%%%%%%%%%%%%%%%%%%%%%%%%%%%%%%%%%%

Treating the strong electric field $E$ as an external background field,
see also \cite{Furry:1951bef} and the discussion after 
Eq.~\eqref{power-series} below,
the remaining dynamical fermionic degrees of freedom are described by the 
Dirac equation ($\hbar=c=1$) 
\bea
\label{Dirac}
\left[i\gamma^\mu(\partial_\mu+iqA_\mu)-m\right] \hat\Psi =0
\,.
\ea
For simplicity, we consider 1+1 dimensions and use the Dirac 
%\sout{chiral}
representation $\gamma^0=\sigma_z$ and $\gamma^1=i\sigma_y$, 
but our results can be generalized to 3+1 dimensions in a straight 
forward manner, see Eq.~\eqref{Wick} below.  
The potential $A_0=0$ and $A_1=A(t)$ describes a purely 
time-dependent electric field $E(t)=-\dot A(t)$. 
As shown in \cite{Kohlfurst:2021skr} the more realistic case of 
colliding pulses can effectively be mapped to this scenario. 

Spatial homogeneity facilitates a plane wave expansion and allows us to 
express the fermionic field operator $\hat\Psi$ in terms of initial 
creation and annihilation operators 
\bea
\label{plane-wave}
\hat\Psi(t,x)=\int\frac{dk}{\sqrt{2\pi}}
\left[\hat a_ku_k(t)+ \hat b_k^\dagger v_{k}(t)\right]e^{ikx}
\,,
\ea
where $u_k(t)$ and $v_k(t)$ evolve according to the Hamiltonian matrix 
$H_k(t)=[k+qA(t)]\sigma_x+m\sigma_z$ and initially possess positive
and negative frequencies, respectively. 
The eigenvalues $\pm\Omega_k(t)$ of the Hamiltonian matrix $H_k(t)$ are 
the eigenfrequencies 
$\Omega_k(t)=\sqrt{[k+qA(t)]^2+m^2}$
and we may 
use the eigenvectors $H_k(t)w_k^\pm=\pm\Omega_k(t)w_k^\pm$
to expand the spinor solutions $u_k(t)$ and $v_k(t)$ via 
\bea
\label{Bogoliubov}
u_k(t)
&=&
\alpha_k(t)w_k^+(t)e^{-i\varphi_k(t)}
+\beta_k(t)w_k^-(t)e^{+i\varphi_k(t)}
\,,
\nn 
v_k(t)
&=&
\alpha_k^*(t)w_k^-(t)e^{+i\varphi_k(t)}
-\beta_k^*(t)w_k^+(t)e^{-i\varphi_k(t)}
\,,\quad 
\ea
with the Bogoliubov coefficients $\alpha_k(t)$ and $\beta_k(t)$
as well as the dynamical phase $\dot\varphi_k(t)=\Omega_k(t)$ 
\cite{Kluger:1998bm, Schmidt:1998vi, Fey:2011if}.

%%%%%%%%%%%%%%%%%%%%%%%%%%%%%%%%%%%%%%%%%%%%%%%%%%%%%%%%%%%%%%%%%%%%%%%%%%%%
%%%%%%%%%%%%%%%%%%%%%%%%%%%%%%%%%%%%%%%%%%%%%%%%%%%%%%%%%%%%%%%%%%%%%%%%%%%%
\paragraph{Correlations}
%%%%%%%%%%%%%%%%%%%%%%%%%%%%%%%%%%%%%%%%%%%%%%%%%%%%%%%%%%%%%%%%%%%%%%%%%%%%
%%%%%%%%%%%%%%%%%%%%%%%%%%%%%%%%%%%%%%%%%%%%%%%%%%%%%%%%%%%%%%%%%%%%%%%%%%%%

Inserting the expansion~\eqref{plane-wave} into the current density 
operator $\hat j^\mu=q\hat{\bar\Psi}\gamma^\mu\hat\Psi$ yields its
expectation values and correlation functions. 
Here, we focus on the equal-time density-density correlation 
with $\hat\rho=\hat j^0$
\bea
\label{density}
\Pi_{00}(t,x-x')=\bra{0}\hat\rho(t,x)\hat\rho(t,x')\ket{0} 
\ea
in the initial vacuum state $\hat a_k\ket{0}=\hat b_k\ket{0}=0$, 
but other quantities such as the current-current correlation 
can be obtained in a completely analogous manner. 
Furthermore, the generalization to different time arguments 
(see the Appendix) can be obtained by adapting the subsequent
arguments accordingly. 

Inserting above expansions and using the Wick theorem 
\cite{Wick:1950ee},
we find (for non-zero distances $r=|x-x'|$) 
\bea
\label{Bloch}
\Pi_{00}(t,r)=-\frac{q^2}{2} \, \lvert \f{b}(t,r) \rvert^2
\,,
\ea
where $\f{b}(t,r)$ is the Fourier transform of
the Bloch vector associated to the pure state $\ket{u_k}\bra{u_k}$ \cite{FBloch, Arecchi:1972td}
\bea 
\label{s-xyz}
b_x(t,r) &=& b_x^{\rm vac}(r)+mI_1(t,r)+i\partial_rI_3(t,r)
\,,
\nn
b_y(t,r) &=& b_y^{\rm vac}(r)+I_2(t,r) 
\,,
\nn
b_z(t,r) &=& b_z^{\rm vac}(r)-mI_3(t,r)+i\partial_rI_1(t,r)
\,.
\ea
The vacuum contributions $b_z^{\rm vac}$ and $b_x^{\rm vac}$ 
are given in terms  of modified Bessel functions $K_0(mr)$ and $K_1(mr)$, 
respectively, and decay exponentially for large distances 
(with $b_y^{\rm vac}=0$ for our case).
The remaining $k$-integrals read 
\bea
\label{k-integrals}
I_1(t,r) &=& \int\frac{dk}{2\pi}
\left[\alpha_k(t)\beta_k^*(t)e^{-2i\varphi_k(t)}+{\rm h.c.}\right]
\frac{e^{i[k+A(t)]r}}{\Omega_k(t)}
\,,
\nn
I_2(t,r) &=& i\int\frac{dk}{2\pi}
\left[\alpha_k(t)\beta_k^*(t)e^{-2i\varphi_k(t)}-{\rm h.c.}\right]
e^{i[k+A(t)]r}
\,,
\nn
I_3(t,r) &=& 2\int\frac{dk}{2\pi}\,
|\beta_k(t)|^2
\frac{e^{i[k+A(t)]r}}{\Omega_k(t)}
\,.
\ea
%

%%%%%%%%%%%%%%%%%%%%%%%%%%%%%%%%%%%%%%%%%%%%%%%%%%%%%%%%%%%%%%%%%%%%%%%%%%%%
%%%%%%%%%%%%%%%%%%%%%%%%%%%%%%%%%%%%%%%%%%%%%%%%%%%%%%%%%%%%%%%%%%%%%%%%%%%%
\paragraph{Stationary-phase analysis} 
%%%%%%%%%%%%%%%%%%%%%%%%%%%%%%%%%%%%%%%%%%%%%%%%%%%%%%%%%%%%%%%%%%%%%%%%%%%%
%%%%%%%%%%%%%%%%%%%%%%%%%%%%%%%%%%%%%%%%%%%%%%%%%%%%%%%%%%%%%%%%%%%%%%%%%%%%

The integrals~\eqref{k-integrals} describing the spread of correlations 
have the same form as those governing the evolution of wave packets 
in quantum mechanics. 
In analogy to the derivation of the group velocity, we infer the 
motion of the correlation peak from the stationary-phase point in the 
$k$-integrations \cite{Schrodinger}.
The third integral $I_3$ does not have a stationary-phase point 
(except $r=0$ which is excluded here) and is thus omitted in the 
following \footnote{Furthermore, for small $|\beta_k(t)|\ll1$,
the integral $I_3$ is suppressed in comparison to $I_1$ and $I_2$.}.
The other two integrals $I_1$ and $I_2$
have the same stationary-phase points at $r=\pm2\partial_k\varphi_k(t)$,
if we cast aside the phases of the Bogoliubov coefficients for a moment.
Using $\dot\varphi_k(t)=\Omega_k(t)$, we see that this relation 
$r=\pm2\partial_k\varphi_k(t)$ matches the classical equation of 
motion $\dot r=2[k+A(t)]/\Omega_k$ where the factor of two stems from 
the fact that $r$ is the distance between the two points $x$ and $x'$. 
Consequently, any offset $\Delta r$ corresponding to the distance 
stemming from the pair creation mechanism is encoded in the phases 
of the Bogoliubov coefficients -- which is a quite natural result.

%%%%%%%%%%%%%%%%%%%%%%%%%%%%%%%%%%%%%%%%%%%%%%%%%%%%%%%%%%%%%%%%%%%%%%%%%%%%
%%%%%%%%%%%%%%%%%%%%%%%%%%%%%%%%%%%%%%%%%%%%%%%%%%%%%%%%%%%%%%%%%%%%%%%%%%%%
\paragraph{Delta pulse} 
%%%%%%%%%%%%%%%%%%%%%%%%%%%%%%%%%%%%%%%%%%%%%%%%%%%%%%%%%%%%%%%%%%%%%%%%%%%%
%%%%%%%%%%%%%%%%%%%%%%%%%%%%%%%%%%%%%%%%%%%%%%%%%%%%%%%%%%%%%%%%%%%%%%%%%%%%

As our first example, let us consider an electric field in the form 
of a delta pulse (see also \cite{Ilderton:2021zej})
\bea
\label{delta}
A(t)=\Delta A\,{\rm sgn}(t)
\,.
\ea
In this case, the final Bogoliubov coefficients are purely real 
$\alpha_k=\cos\vartheta_k$ and 
$\beta_k=\sin\vartheta_k$ with the mixing angle 
$\vartheta_k=\arctan([k+\Delta A/2]/m)-\arctan([k-\Delta A/2]/m)$. 
As a result, there is no offset and $r$ starts as $r=0$ for $t=0$. 
Intuitively, the pairs are created at the same position -- which is 
consistent with the picture in the Introduction since we are deep 
in the Breit-Wheeler regime. 

%%%%%%%%%%%%%%%%%%%%%%%%%%%%%%%%%%%%%%%%%%%%%%%%%%%%%%%%%%%%%%%%%%%%%%%%%%%%
%%%%%%%%%%%%%%%%%%%%%%%%%%%%%%%%%%%%%%%%%%%%%%%%%%%%%%%%%%%%%%%%%%%%%%%%%%%%
\paragraph{Sauter pulse} 
%%%%%%%%%%%%%%%%%%%%%%%%%%%%%%%%%%%%%%%%%%%%%%%%%%%%%%%%%%%%%%%%%%%%%%%%%%%%
%%%%%%%%%%%%%%%%%%%%%%%%%%%%%%%%%%%%%%%%%%%%%%%%%%%%%%%%%%%%%%%%%%%%%%%%%%%%

As our next example let us consider the Sauter pulse with
maximum strength $E_0$ and width $\tau$
\bea
\label{Sauter}
A(t)=E_0\tau\tanh\left(\frac{t}{\tau}\right) 
\,,
\ea
which interpolates between the constant-field limit for $\tau\to\infty$ 
(Sauter-Schwinger regime) and the delta-pulse limit for $\tau\to 0$ 
and $E_0\to\infty$ such that $E_0\tau=\Delta A$ remains constant 
(Breit-Wheeler regime). 
The Sauter pulse~\eqref{Sauter} admits exact solutions of the Dirac 
equation~\eqref{Dirac} in terms of hypergeometric functions yielding 
analytic expressions of the asymptotic (for $t\gg\tau$) 
Bogoliubov coefficients in terms of $\Gamma$ functions 
\cite{Sauter:1931zz, Nikishov:1970br}.

Since the maximum pair creation probability $|\beta_k|^2$ is obtained 
for $k=0$, we focus on this value in the following 
\footnote{Actually, even though $k=0$ yields the maximum
pair creation probability $|\beta_k|^2$, the dominant contribution 
to the correlations is shifted slightly, especially for late times, 
but this small deviation does not change our main results.}.
The additional phase shift $\Delta\varphi_k$ from the 
Bogoliubov coefficients results in the offset 
$\Delta r=2\partial_k\Delta\varphi_k\big|_{k=0}$
\bea
\label{offset}
\Delta r
&=& 
\frac{2m}{qE_0}\,{\mathfrak J}\left(\frac{m}{qE_0\tau}\right)
%+
\nn
&&
+\frac{2qE_0\tau^2}{\omega_\infty}
\Re\left\{\psi(i\omega_\infty\tau)-\psi(iqE_0\tau^2)\right\}
\,,
%\quad 
%\nn
\ea
where $\psi(z)=\partial_z[\ln\Gamma(z)]$ is the digamma function and 
$\omega_\infty=\sqrt{m^2+(qE_0\tau)^2}$ the final energy. 
The remaining contribution ${\mathfrak J}(\gamma)$ is defined as
\bea
\label{J-integral}
{\mathfrak J}(\gamma)
=
\frac{{\rm arsinh}\,\gamma-\ln\sqrt{\gamma^2+1}}{\gamma\sqrt{\gamma^2+1}}
%=
%\frac{{\rm arsinh} \left( \gamma \right)}{\gamma\sqrt{\gamma^2 + 1}} 
%- \frac{{\rm ln} \left( \sqrt{\gamma^2 + 1} \right)}
%{\gamma \sqrt{\gamma^2 + 1}}
\,.
\ea
%
%\bea
%\label{J-integral}
%{\mathfrak J}(\gamma)=\frac1\gamma\int\limits_0^\infty dy
%\left[
%\frac{1}{\sqrt{\gamma^2+1}}-\frac{\tanh y}{\sqrt{\gamma^2+\tanh^2y}}
%\right]
%\,.
%\ea
%
Note that the argument $\gamma=m/(qE_0\tau)$ of 
${\mathfrak J}(\gamma)$ is just the Keldysh parameter $\gamma$ 
which can be used to distinguish the non-perturbative 
(tunneling) Sauter-Schwinger regime for $\gamma\ll1$ 
from the perturbative (dynamical) Breit-Wheeler regime for $\gamma\gg1$. 

Let us now discuss these regimes. 
First of all, the offset~\eqref{offset} is always non-negative 
$\Delta r\geq0$.  
In the Breit-Wheeler (i.e., delta-pulse) limit 
$\tau\to0\leadsto\gamma\to\infty$ discussed above, 
the offset vanishes $\Delta r\to0$ as expected. 
In the Sauter-Schwinger limit, on the other hand, the contribution 
from the digamma functions in the second line of Eq.~\eqref{offset} 
cancel each other and Eq.~\eqref{J-integral} can be
approximated via ${\mathfrak J}(\gamma)=1-\gamma/2+\ord(\gamma^2)$. 
As a result, the offset $\Delta r$ indeed approaches the tunneling 
distance $2m/(qE_0)$,
as expected from the arguments in the Introduction.  

%%%%%%%%%%%%%%%%%%%%%%%%%%%%%%%%%%%%%%%%%%%%%%%%%%%%%%%%%%%%%%%%%%%%%%%%%%%%
%%%%%%%%%%%%%%%%%%%%%%%%%%%%%%%%%%%%%%%%%%%%%%%%%%%%%%%%%%%%%%%%%%%%%%%%%%%%
\paragraph{WKB approach} 
%%%%%%%%%%%%%%%%%%%%%%%%%%%%%%%%%%%%%%%%%%%%%%%%%%%%%%%%%%%%%%%%%%%%%%%%%%%%
%%%%%%%%%%%%%%%%%%%%%%%%%%%%%%%%%%%%%%%%%%%%%%%%%%%%%%%%%%%%%%%%%%%%%%%%%%%%

In cases where an exact solution (as for the Sauter pulse) is not 
available, one can study the Bogoliubov coefficients within the 
WKB approximation \cite{PhysRevD.2.1191, Oertel:2016vsg}. % for example.
In terms of the ratio of the Bogoliubov coefficients 
$R_k(t)=\beta_k(t)/\alpha_k(t)$, we find the Riccati equation 
\bea
\label{Riccati}
\dot R_k(t)=-\frac{mqE(t)}{2\Omega_k^2(t)}
\left[
e^{-2i\varphi_k(t)}+e^{+2i\varphi_k(t)}R^2_k(t)
\right] 
\,.  
\ea
This scalar first-order equation is equivalent to the original spinor 
Dirac equation~\eqref{Dirac}, but its non-linearity renders it 
difficult to solve exactly. 

If the pair-creation probability is small $|\beta_k|^2\ll1$, however, 
we may use the unitarity relation $|\alpha_k|^2+|\beta_k|^2=1$ 
to approximate $|\beta_k|^2\approx|R_k|^2$, such that 
$|R_k|^2\ll1$. 
Neglecting the non-linear term $R^2_k(t)$ in the Riccati 
equation~\eqref{Riccati} then allows us to estimate the 
pair-creation amplitude $R_k^{\rm out}=R_k(t\to\infty)$
%probability 
via 
\bea
\label{WKB}
R_k^{\rm out}
%R_k(t\to\infty)
\approx-qm\int\limits_{-\infty}^{+\infty} dt\,
\frac{E(t)}{2\Omega_k^2(t)}\,e^{-2i\varphi_k(t)}
\,.
\ea
Similarly to the stationary-phase analysis used above, 
the above $t$-integral can be analytically continued into 
the complex plane, where it can be approximated by 
contributions from poles, branch cuts or saddle points etc. 

%%%%%%%%%%%%%%%%%%%%%%%%%%%%%%%%%%%%%%%%%%%%%%%%%%%%%%%%%%%%%%%%%%%%%%%%%%%%
%%%%%%%%%%%%%%%%%%%%%%%%%%%%%%%%%%%%%%%%%%%%%%%%%%%%%%%%%%%%%%%%%%%%%%%%%%%%
\paragraph{Double Sauter pulse} 
%%%%%%%%%%%%%%%%%%%%%%%%%%%%%%%%%%%%%%%%%%%%%%%%%%%%%%%%%%%%%%%%%%%%%%%%%%%%
%%%%%%%%%%%%%%%%%%%%%%%%%%%%%%%%%%%%%%%%%%%%%%%%%%%%%%%%%%%%%%%%%%%%%%%%%%%%

Employing the WKB approach sketched above, we may treat our next 
example, the double Sauter pulse 
\bea
\label{double}
A(t)=E_1\tau_1\tanh\left(\frac{t}{\tau_1}\right)+
E_2\tau_2\tanh\left(\frac{t}{\tau_2}\right)
\,,
\ea
where $E_2\ll E_1\ll E_{\rm cr}$ and $\tau_1\gg\tau_2\gg1/m$ 
is assumed. 
The first term describes a strong and slow pulse with a small 
Keldysh parameter $\gamma_1=m/(qE_1\tau_1)\ll1$ while the second term 
describes a faster and weaker pulse with a large  
Keldysh parameter $\gamma_2=m/(qE_2\tau_2)\gg1$. 

Taken separately, the two pulses would be in the Sauter-Schwinger 
and the Breit-Wheeler regimes, respectively. 
However, their combined impact can lead to a significantly enhanced 
pair-creation probability, which is %usually 
referred to as the dynamically assisted Sauter-Schwinger effect 
\cite{PhysRevLett.101.130404}.
Here, the figure of merit is the combined Keldysh parameter 
$\gamma_{12}=m/(qE_1\tau_2)$ which is assumed to be of order unity \cite{Keldysh:1965ojf}.

As already discussed in previous works \cite{PhysRevLett.101.130404}, 
the dynamically assisted
Sauter-Schwinger effect sets in when this combined Keldysh parameter 
exceeds the threshold value of $\gamma_{12}\geq\pi/2$, which is the 
regime we consider in the following. 
When analytically continuing the integral~\eqref{WKB} for the double 
Sauter pulse~\eqref{double} into the complex plane, the first 
singularities one encounters are the poles of the faster pulse at 
$t_*=\pm i\pi\tau_2/2$ \cite{Linder:2015vta}.
Under the assumptions stated above, they yield the dominant 
contribution to the integral~\eqref{WKB} such that the phase 
of $R_k$
is determined by $e^{-2i\varphi_k(t_*)}$. 
For the phase function $\varphi_k(t)$ itself, the weaker pulse 
can be neglected due to $E_1\gg E_2$ and the slower pulse can 
be approximated by a constant field due to $\tau_1\gg\tau_2$  
such that
\bea
\label{double-phase}
\varphi_k(t)\approx\frac{m^2}{qE_1}
\left[
g\left(\frac{k+E_1t}{m}\right)-g\left(\frac{k}{m}\right)
\right] 
\,,
\ea
with the auxiliary function 
$g(\kappa)=\kappa\sqrt{\kappa^2+1}+{\rm arsinh}\,\kappa$
with 
$g'(\kappa)=2\sqrt{\kappa^2+1}$,
see \cite{Fey:2011if}.
Taking the $k$-derivative at $k=0$ 
and using that the phase of $R_k$ is opposite to the phase of
$\alpha_k\beta_k^*$ in Eq.~\eqref{k-integrals}
yields the offset 
\bea
\label{double-offset}
\Delta r
\approx 
\frac{2m}{qE_1}
\left[1-\sqrt{1-\left(\frac{\pi}{2}\,\frac{qE_1\tau_2}{m}\right)^2}
\right]\,. 
\ea
Apart from the pre-factor $2m/(qE_1)$, which is just the tunneling
length for a constant field $E_1$, this quantity depends on the 
combined Keldysh parameter $\gamma_{12}$.
At the threshold value $\gamma_{12}=\pi/2$, i.e., the onset of 
dynamical assistance, the offset equals this tunneling length.
Increasing the combined Keldysh parameter $\gamma_{12}$ 
enhances the pair-creation probability and reduces the offset, 
which approaches zero in the limit of large $\gamma_{12}\to\infty$. 
This behavior again fits nicely to the intuitive picture sketched 
in the Introduction. 

%%%%%%%%%%%%%%%%%%%%%%%%%%%%%%%%%%%%%%%%%%%%%%%%%%%%%%%%%%%%%%%%%%%%%%%%%%%%
%%%%%%%%%%%%%%%%%%%%%%%%%%%%%%%%%%%%%%%%%%%%%%%%%%%%%%%%%%%%%%%%%%%%%%%%%%%%
\paragraph{World-line instanton picture}
%%%%%%%%%%%%%%%%%%%%%%%%%%%%%%%%%%%%%%%%%%%%%%%%%%%%%%%%%%%%%%%%%%%%%%%%%%%%
%%%%%%%%%%%%%%%%%%%%%%%%%%%%%%%%%%%%%%%%%%%%%%%%%%%%%%%%%%%%%%%%%%%%%%%%%%%%

The result~\eqref{double-offset} has an intuitive geometric
interpretation in the world-line instanton picture 
\cite{Affleck:1981bma, Schubert:2001he, Dunne:2005sx, Dumlu:2011cc, Corradini:2015tik}.
In this approach, electron-positron pair creation is associated to 
a closed world-line in Euclidean space $(it,x)$.
For a constant field $E_1$, it is just a circle with the radius $m/(qE_1)$. 
Adding a time dependent field such as in Eq.~\eqref{double} then 
introduces reflecting ``barriers'' at imaginary times 
$t_*=\pm i\pi\tau_2/2$ which deform the instanton trajectory 
to an almond like shape
if the combined Keldysh parameter $\gamma_{12}$ exceeds the threshold
\cite{Schneider:2014mla}.
In between the two reflection points $t_*=\pm i\pi\tau_2/2$ we still 
have approximately (for $E_1\gg E_2$) circular segments with the same 
radius such that the turning points in space shrink from $x_*=\pm m/(qE)$ 
to the reduced %value
distance~\eqref{double-offset}, if we consider the dominant
instanton at $k=0$.

%%%%%%%%%%%%%%%%%%%%%%%%%%%%%%%%%%%%%%%%%%%%%%%%%%%%%%%%%%%%%%%%%%%%%%%%%%%%
%%%%%%%%%%%%%%%%%%%%%%%%%%%%%%%%%%%%%%%%%%%%%%%%%%%%%%%%%%%%%%%%%%%%%%%%%%%%
\paragraph{Wigner formalism} 
%%%%%%%%%%%%%%%%%%%%%%%%%%%%%%%%%%%%%%%%%%%%%%%%%%%%%%%%%%%%%%%%%%%%%%%%%%%%
%%%%%%%%%%%%%%%%%%%%%%%%%%%%%%%%%%%%%%%%%%%%%%%%%%%%%%%%%%%%%%%%%%%%%%%%%%%%

The Wigner formalism \cite{Wigner:1932eb} provides an approach to QED in strong
fields which allows for efficient numerical calculations and is 
particularly suited for investigating the correlations considered here. 
To demonstrate this, let us first generalize the 
correlator~\eqref{density} to 3+1 dimensions, taking into account all 
possible combinations of the current density four vector 
\bea
\label{correlator}
\Pi^{\mu\nu}(t,\f{r},\f{r}')
=
\bra{0}\hat j^\mu(t,\f{r})\,\hat j^\nu(t,\f{r}')\ket{0}
\,.
\ea
Inserting 
$\hat j^\mu=q\hat{\bar\Psi}\gamma^\mu\hat\Psi=
q\hat{\bar\Psi}^a\gamma^\mu_{ab}\hat\Psi^b$
and applying the Wick theorem, the correlated (and renormalized) 
part $\Pi^{\mu\nu}_{\rm corr}(t,\f{r},\f{r}')$ 
can be obtained by omitting all contributions which 
do not depend on the distance $\f{r}-\f{r}'$
\bea
\label{Wick}
\Pi^{\mu\nu}_{\rm corr}%(t,\f{r},\f{r}')
=
\gamma^\mu_{ab}\gamma^\nu_{cd}
\bra{0}
\hat{\bar\Psi}^a_{t,\fk{r}}\hat\Psi^d_{t,\fk{r}'}
\ket{0}
\bra{0}
\hat\Psi^b_{t,\fk{r}}
\hat{\bar\Psi}^c_{t,\fk{r}'}
\ket{0}
\,.
\ea
As a result, $\Pi^{\mu\nu}_{\rm corr}$ is uniquely 
determined by the two-point functions 
$\bra{0}\hat{\bar\Psi}^a_{t,\fk{r}}\hat\Psi^b_{t,\fk{r}'}\ket{0}=
\bra{0}\hat{\bar\Psi}^a(t,\f{r})\hat\Psi^b(t,\f{r}')\ket{0}$. 

These quantities are also the central element of the 
Wigner formalism where they are represented by the 
matrix-valued Wigner function \cite{PhysRevD.44.1825}
\bea
\label{Wigner}
{\cal W}^{ab}(t,\f{r},\f{p})
=
\frac12\int d^3s\, 
e^{-i\fk{p}\cdot\fk{s}+
iq\int_{-1/2}^{+1/2}d\xi\,\fk{s}\cdot\fk{A}(t,\fk{r}+\xi\fk{s})}
\times 
\nn
\bra{0}
\left[
\hat{\bar\Psi}^b(t,\f{r}-\f{s}/2),\hat\Psi^a(t,\f{r}+\f{s}/2) 
\right] 
\ket{0}
\,.\quad 
\ea
Using the Dirac equation~\eqref{Dirac} in the Furry picture, it is 
possible to derive a linear set of first-order evolution equations 
for the components ${\cal W}^{ab}$, which can then be solved numerically,
see, e.g., \cite{Hebenstreit:2010vz, Hebenstreit:2011wk, Blinne:2013via, Ababekri:2019dkl, Aleksandrov:2019ddt, Diez:2022ywi, Edwards:2025cco}.

\begin{figure}[bht]
\includegraphics[width=0.235\textwidth]{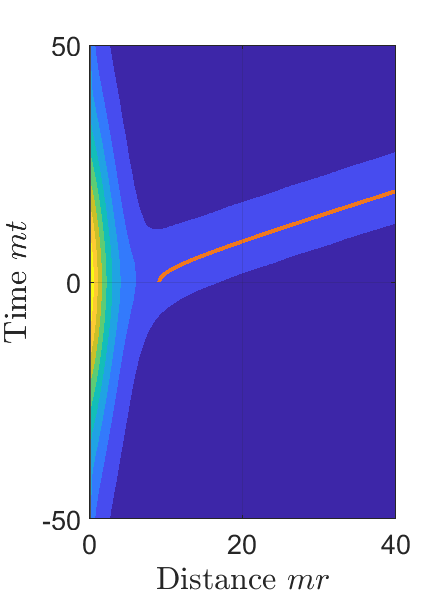}
\hfill 
\includegraphics[width=0.235\textwidth]{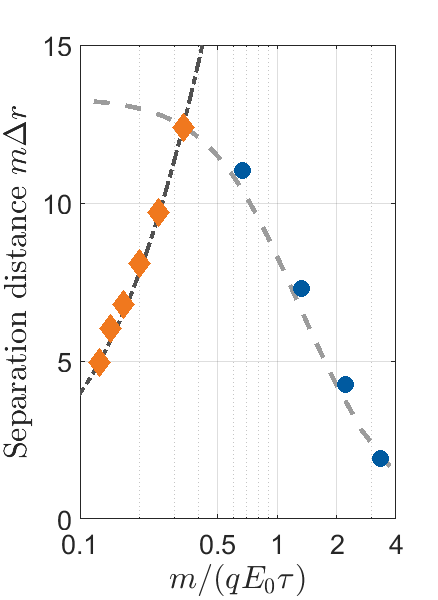}
\caption{Left: numerically obtained correlator~\eqref{density}
as a function of time $t$ and distance $r= \lvert x-x' \rvert>0$
for a Sauter pulse~\eqref{Sauter} with $E_0=E_{\rm cr}/4$ and 
$\tau=20/m$ such that $\gamma=1/5$. 
The orange curve displays the correlation peak after the pulse, 
propagated back to $t=0$ via the classical equation of motion. 
Right: comparison between the numerical (orange and blue markers)
results of this back-propagation %(orange and blue markers) 
and the corresponding analytical (dashed lines)
prediction~\eqref{offset}.
The orange diamonds and the black dashed curve correspond to
a fixed pulse width $\tau=20/m$ and varying field strength $E_0$
whereas the blue dots and the dashed grey curve are obtained for 
fixed field strength $E_0=0.15~E_{\rm cr}$ and varying pulse width.
%
%for fixed width $\tau=20/m$ 
%and varying field strength (orange diamonds versus black dashed curve) 
%as well as fixed field strength $E_0=0.15~E_{\rm cr}$ and varying width 
%(blue dots versus dashed grey curve).
}
\label{fig:Sauter}
\end{figure}

Using this approach, we calculated the correlator~\eqref{density} 
for a Sauter pulse~\eqref{Sauter} with $E_0=E_{\rm cr}/4$ and 
$\tau=20/m$ (such that $\gamma=1/5$) numerically as a consistency check, 
see Fig.~\ref{fig:Sauter} left. 
Since the Wigner formalism does also allow us to access the pair-creation 
spectra, we confirmed that the maximum is indeed at $k=0$.
Note, however, that $k$ is the canonical momentum, which differs from 
the mechanical momentum due to the acceleration by the field. 
Numerically finding the maximum of the correlations at a given time 
$t_{\rm after} = 3\tau$
sufficiently after the pulse and using these ``initial'' data for 
propagating back to time $t=0$ (where the electric field is maximum 
and thus the dominant contribution to pair creation is expected) 
yields the orange curve in Fig.~\ref{fig:Sauter} left. 
The offset $\Delta r$ at $t=0$ nicely confirms the intuitive 
picture of a finite tunneling length. 
By varying the field strength $E_0$ and the pulse width $\tau$, 
we compared our numerical results with the analytical 
prediction~\eqref{offset} and also found good agreement, see 
Fig.~\ref{fig:Sauter} right.

%%%%%%%%%%%%%%%%%%%%%%%%%%%%%%%%%%%%%%%%%%%%%%%%%%%%%%%%%%%%%%%%%%%%%%%%%%%%
%%%%%%%%%%%%%%%%%%%%%%%%%%%%%%%%%%%%%%%%%%%%%%%%%%%%%%%%%%%%%%%%%%%%%%%%%%%%

%%%%%%%%%%%%%%%%%%%%%%%%%%%%%%%%%%%%%%%%%%%%%%%%%%%%%%%%%%%%%%%%%%%%%%%%%%%%
%%%%%%%%%%%%%%%%%%%%%%%%%%%%%%%%%%%%%%%%%%%%%%%%%%%%%%%%%%%%%%%%%%%%%%%%%%%%
\paragraph{Conclusions} 
%%%%%%%%%%%%%%%%%%%%%%%%%%%%%%%%%%%%%%%%%%%%%%%%%%%%%%%%%%%%%%%%%%%%%%%%%%%%
%%%%%%%%%%%%%%%%%%%%%%%%%%%%%%%%%%%%%%%%%%%%%%%%%%%%%%%%%%%%%%%%%%%%%%%%%%%%

We study the creation of electron-positron pairs by strong electric fields 
via investigating the spread of correlations between the induced charge 
densities at different positions. 
Our analytical and numerical results support the intuitive picture that 
the electrons and positrons are created at a finite distance corresponding 
to the tunneling length in the Sauter-Schwinger regime whereas they emerge 
from the same position in the Breit-Wheeler regime, 
see also \cite{Gies:2005bz}.
Intermediate distances are found in a combination of both mechanisms 
(dynamical assistance). 

Of course, one should be careful with such semi-classical pictures as the 
Heisenberg uncertainty relation invalidates the simultaneous assignment 
of a precise position and momentum to a particle. 
An analogous uncertainty principle applies to the time of creation. 
Here we overcome this difficulty by studying correlations which are 
defined via averages over many realizations. 
Nevertheless, a good understanding in terms of semi-classical pictures 
is important.
As one example, let us mention numerical simulations of strong-field 
QED phenomena such as pair creation in QED cascades, which often invoke 
semi-classical particle trajectories. 
Accurate simulations should take a finite pair-creation distance 
into account. 
Related phenomena such as back-reaction and radiation are discussed 
in the Appendix. 
Going from QED to other fields such as QCD, our findings should also 
be relevant to phenomena such as string breaking, which are similar 
to QED pair creation.

%\red{PRL criteria: 1) open new research avenue, 2) solve critical problem, 3) introduce new methods of significant impact 4) intrinsic interest for general audience}

\appendix 

%%%%%%%%%%%%%%%%%%%%%%%%%%%%%%%%%%%%%%%%%%%%%%%%%%%%%%%%%%%%%%%%%%%%%%%%%%%%
%%%%%%%%%%%%%%%%%%%%%%%%%%%%%%%%%%%%%%%%%%%%%%%%%%%%%%%%%%%%%%%%%%%%%%%%%%%%
\section{Appendix: back-reaction and radiation} 
%%%%%%%%%%%%%%%%%%%%%%%%%%%%%%%%%%%%%%%%%%%%%%%%%%%%%%%%%%%%%%%%%%%%%%%%%%%%
%%%%%%%%%%%%%%%%%%%%%%%%%%%%%%%%%%%%%%%%%%%%%%%%%%%%%%%%%%%%%%%%%%%%%%%%%%%%

The space-time dependent correlation functions discussed above are 
also relevant for other aspects of pair creation, such as 
back-reaction and radiation phenomena \cite{Fauth:2021nwe}.
In natural units, the elementary charge $q$ is a dimension-less quantity.
Thus, we may consider the formal limit $q\to0$ and treat $q$ as an 
%formal 
expansion parameter for power series of the fermionic $\hat\Psi$ 
and bosonic $\hat A^\mu$ field operators 
\bea
\label{power-series}
\hat\Psi &=& \hat\Psi_0 + q\hat\Psi_1 + q^2\hat\Psi_2 + \ord(q^3) 
\,,
\nn 
\hat A^\mu &=& \frac{A^\mu_{-1}}{q} + \hat A^\mu_0 + 
q\hat A^\mu_1 + q^2\hat A^\mu_2 + \ord(q^3) 
\,.
\ea
Inserting these series into the exact equations of motion 
$[i\gamma^\mu(\partial_\mu+iq\hat A_\mu)-m]\hat\Psi=0$ and 
$\Box\hat A^\mu=q\hat{\bar\Psi}\gamma^\mu\hat\Psi$ 
(in the Lorenz gauge) and expanding into powers of $q$ 
allows us to sort the various contributions. 

%%%%%%%%%%%%%%%%%%%%%%%%%%%%%%%%%%%%%%%%%%%%%%%%%%%%%%%%%%%%%%%%%%%%%%%%%%%%
\paragraph{Classical background field}
%%%%%%%%%%%%%%%%%%%%%%%%%%%%%%%%%%%%%%%%%%%%%%%%%%%%%%%%%%%%%%%%%%%%%%%%%%%%

The term $A^\mu_{-1}$ describes the classical background field 
$A^\mu_{\rm class}=A^\mu_{-1}/q$ with $\Box A^\mu_{\rm class}=0$.  
(We are assuming that it is emitted elsewhere and hence we do not 
include its source $j^\mu_{\rm class}$). 

%%%%%%%%%%%%%%%%%%%%%%%%%%%%%%%%%%%%%%%%%%%%%%%%%%%%%%%%%%%%%%%%%%%%%%%%%%%%
\paragraph{Zeroth order}
%%%%%%%%%%%%%%%%%%%%%%%%%%%%%%%%%%%%%%%%%%%%%%%%%%%%%%%%%%%%%%%%%%%%%%%%%%%%

The fermionic zeroth-order field $\hat\Psi_0$ obeys the 
Dirac equation ${\cal D}_{\rm class}\hat\Psi_0=0$
in the classical background $A^\mu_{\rm class}$ with 
${\cal D}_{\rm class}=i\gamma^\mu(\partial_\mu+iqA_\mu^{\rm class})-m$
as in the Furry picture~\eqref{Dirac}. 
The bosonic zeroth-order field $\hat A^\mu_0$ has no source 
$\Box\hat A^\mu_0=0$ and is just the ordinary free photon field 
(required for obtaining the correct commutation relations, for example). 
For these linear quantum fields, the Wick theorem can be applied. 

%%%%%%%%%%%%%%%%%%%%%%%%%%%%%%%%%%%%%%%%%%%%%%%%%%%%%%%%%%%%%%%%%%%%%%%%%%%%
\paragraph{First order}
%%%%%%%%%%%%%%%%%%%%%%%%%%%%%%%%%%%%%%%%%%%%%%%%%%%%%%%%%%%%%%%%%%%%%%%%%%%%

The first-order term $\hat A^\mu_1$, on the other hand, 
satisfies 
$\Box\hat A^\mu_1=\hat{\bar\Psi}_0\gamma^\mu\hat\Psi_0$ 
which can be solved in terms of the retarded Green's function,  
i.e., the inverse operator $\Box_{\rm ret}^{-1}$. 
%${\cal G}_{\rm ret}$. 
%
The first order $\hat\Psi_1$ is sourced by a product of the 
zeroth-order fields 
${\cal D}_{\rm class}\hat\Psi_1=\gamma_\mu\hat A^\mu_0\hat\Psi_0$
which can also be solved via 
$\hat\Psi_1={\cal D}_{\rm class}^{-1}\gamma_\mu\hat A^\mu_0\hat\Psi_0$ 
but now the retarded Green's function for the Dirac equation~\eqref{Dirac}
in the background field $A^\mu_{\rm class}$ should be used. 

%%%%%%%%%%%%%%%%%%%%%%%%%%%%%%%%%%%%%%%%%%%%%%%%%%%%%%%%%%%%%%%%%%%%%%%%%%%%
\paragraph{Second order} 
%%%%%%%%%%%%%%%%%%%%%%%%%%%%%%%%%%%%%%%%%%%%%%%%%%%%%%%%%%%%%%%%%%%%%%%%%%%%

The second-order term $\hat A^\mu_2$ of the photon field satisfies 
$\Box\hat A^\mu_2=\hat{\bar\Psi}_0\gamma^\mu\hat\Psi_1+
\hat{\bar\Psi}_1\gamma^\mu\hat\Psi_0$. 
Inserting the first-order result 
$\hat\Psi_1={\cal D}_{\rm class}^{-1}\gamma_\mu\hat A^\mu_0\hat\Psi_0$ 
discussed above, $\hat A^\mu_2$ is given by two 
Green's functions acting on a tri-linear form of one $\hat A^\mu_0$
and two $\hat\Psi_0$ fields. 
The second order $\hat\Psi_2$ obeys  
${\cal D}_{\rm class}\hat\Psi_2=\gamma_\mu
(\hat A^\mu_1\hat\Psi_0+\hat A^\mu_0\hat\Psi_1)$.
Again inserting the first-order results from above, 
it contains two contributions, the first one is tri-linear in 
$\hat\Psi_0$ and the second one is a tri-linear form of two 
$\hat A^\mu_0$ and one $\hat\Psi_0$ field.

%%%%%%%%%%%%%%%%%%%%%%%%%%%%%%%%%%%%%%%%%%%%%%%%%%%%%%%%%%%%%%%%%%%%%%%%%%%%
\paragraph{Back-reaction}
%%%%%%%%%%%%%%%%%%%%%%%%%%%%%%%%%%%%%%%%%%%%%%%%%%%%%%%%%%%%%%%%%%%%%%%%%%%%

As the first application, let us study the back-reaction onto the 
classical background $A^\mu_{\rm class}$, e.g., its depletion by pair creation \cite{Copinger:2024pai}.
To lowest order, this can be done by calculating the expectation value 
$\langle\hat A^\mu\rangle$ of the field operator~\eqref{power-series}.   
Due to $\langle\hat A^\mu_0\rangle=0$ in vacuum, the lowest non-trivial order is
the first-order correction $\langle\hat A^\mu_1\rangle$ which obeys 
$\Box\langle\hat A^\mu_1\rangle=
\langle\hat{\bar\Psi}_0\gamma^\mu\hat\Psi_0\rangle$ 
and thus can be solved by 
$\langle\hat A^\mu_1\rangle=\Box_{\rm ret}^{-1}
\langle\hat{\bar\Psi}_0\gamma^\mu\hat\Psi_0\rangle$ 
where the current 
$q\langle\hat{\bar\Psi}_0\gamma^\mu\hat\Psi_0\rangle$ can be 
obtained by the Wigner approach described above 
\cite{Kluger:1992md, Bloch:1999eu, Roberts:2002py, Pla:2020tpq}. 
% for example.

%%%%%%%%%%%%%%%%%%%%%%%%%%%%%%%%%%%%%%%%%%%%%%%%%%%%%%%%%%%%%%%%%%%%%%%%%%%%
\paragraph{Radiation}
%%%%%%%%%%%%%%%%%%%%%%%%%%%%%%%%%%%%%%%%%%%%%%%%%%%%%%%%%%%%%%%%%%%%%%%%%%%%

If we want to study radiation away from the classical background 
$A^\mu_{\rm class}$, e.g., the probabilities of photons emitted into 
a different direction, we have to consider the two-point function 
$\langle\hat A^\mu(t,\f{r})\hat A^\nu(t',\f{r}')\rangle$.
To lowest order, it yields the vacuum term 
$\langle\hat A^\mu_0(t,\f{r})\hat A^\nu_0(t',\f{r}')\rangle$. 
Since the expectation values 
$\langle\hat A^\mu_0(t,\f{r})\hat A^\nu_1(t',\f{r}')\rangle=0$ 
are linear in $\hat A^\mu_0$ and thus vanish due to the Wick theorem 
and $\langle\hat A^\mu_0\rangle=0$, the lowest non-trivial order is 
the second order comprised of the two contributions 
$\langle\hat A_1^\mu(t,\f{r})\hat A_1^\nu(t',\f{r}')\rangle$
as well as the mixed term 
$\langle\hat A_0^\mu(t,\f{r})\hat A_2^\nu(t',\f{r}')\rangle$. 

Again using the results above and the Wick theorem, the latter mixed 
term can be expressed as a convolution of the two Green's functions 
$\Box_{\rm ret}^{-1}$ and ${\cal D}_{\rm class}^{-1}$ with the product 
of zeroth-order bosonic 
$\langle\hat A^\mu_0(t_1,\f{r}_1)\hat A^\nu_0(t_2,\f{r}_2)\rangle$
and fermionic 
$\langle\hat{\bar\Psi}_0^a(t_3,\f{r}_3)\hat\Psi_0^b(t_4,\f{r}_4)\rangle$
two-point functions, but now at different time arguments.
The more interesting term 
$\langle\hat A_1^\mu(t,\f{r})\hat A_1^\nu(t',\f{r}')\rangle$
could be obtained by acting two retarded Green's functions 
$\Box_{\rm ret}^{-1}$ onto the fermionic 
four-point functions~\eqref{correlator}, 
but again for two space-time arguments $t,\f{r}$ and $t',\f{r}'$, 
see also \cite{Aleksandrov:2026lbc}.

%%%%%%%%%%%%%%%%%%%%%%%%%%%%%%%%%%%%%%%%%%%%%%%%%%%%%%%%%%%%%%%%%%%%%%%%%%%%
\paragraph{Double-time correlators}
%%%%%%%%%%%%%%%%%%%%%%%%%%%%%%%%%%%%%%%%%%%%%%%%%%%%%%%%%%%%%%%%%%%%%%%%%%%%

These considerations motivate the generalization of the correlators 
considered here to two time arguments. 
Using the formulation in terms of the Bogoliubov coefficients -- 
obtained from an exact solution or via the WKB approximation -- 
the generalization to double-time correlators is straight forward. 
Generalizing the numerical Wigner approach to two time arguments 
could be achieved via considering the double evolution along $t$ 
and $t'$ \cite{Zubarev, Baym:1961zz, Keldysh:1964ud} or by using the 
% double-time Greens function 
covariant Wigner function \cite{Vasak:1987um} where the three-vectors 
in Eq.~\eqref{Wigner} are replaced by four-vectors.  

%%%%%%%%%%%%%%%%%%%%%%%%%%%%%%%%%%%%%%%%%%%%%%%%%%%%%%%%%%%%%%%%%%%%%%%%%%%%
\paragraph{Radiation reaction}
%%%%%%%%%%%%%%%%%%%%%%%%%%%%%%%%%%%%%%%%%%%%%%%%%%%%%%%%%%%%%%%%%%%%%%%%%%%%

Higher orders in the fermionic operator do also contain phenomena 
such as radiation reaction effects 
\cite{Dirac:1938nz, DiPiazza:2009zz, Blackburn:2014cig, Los:2024ysw}.
Since bi-linear expectation values containing 
$\hat\Psi_1$ and $\hat\Psi_0$ vanish due to $\langle\hat A^\mu_0\rangle=0$,
one has to go to second order $q^2$ for deriving modifications 
of the fermionic energy density or the current on top of the 
Furry picture $\hat\Psi_0$.
The bi-linear expectation values containing two $\hat\Psi_1$
can be expressed as a convolution of two Green's functions 
${\cal D}_{\rm class}^{-1}$ with the product of zeroth-order bosonic 
$\langle\hat A^\mu_0(t_1,\f{r}_1)\hat A^\nu_0(t_2,\f{r}_2)\rangle$
and fermionic 
$\langle\hat{\bar\Psi}_0^a(t_3,\f{r}_3)\hat\Psi_0^b(t_4,\f{r}_4)\rangle$
two-point functions.

The more interesting contribution stems from 
expectation values containing $\hat\Psi_2$ and $\hat\Psi_0$.  
One term again yields the product of zeroth-order bosonic 
%$\langle\hat A^\mu_0(t_1,\f{r}_1)\hat A^\nu_0(t_2,\f{r}_2)\rangle$
and fermionic 
%$\langle\hat{\bar\Psi}_0^a(t_3,\f{r}_3)\hat\Psi_0^b(t_4,\f{r}_4)\rangle$
two-point functions, but the other term leads to fermionic 
four-point functions of $\hat\Psi_0$ such as in Eq.~\eqref{correlator}, 
but now with three different space-time arguments. 
These considerations motivate further investigation of 
such space-time dependent correlation functions
$\langle\hat{\bar\Psi}_0^a(t,\f{r})\hat\Psi_0^b(t',\f{r}')\rangle$.

\acknowledgments 

%%%%%%%%%%%%%%%%%%%%%%%%%%%%%%%%%%%%%%%%%%%%%%%%%%%%%%%%%%%%%%%%%%%%%%%%%%%%
%%%%%%%%%%%%%%%%%%%%%%%%%%%%%%%%%%%%%%%%%%%%%%%%%%%%%%%%%%%%%%%%%%%%%%%%%%%%
\paragraph{Acknowledgments} 
%%%%%%%%%%%%%%%%%%%%%%%%%%%%%%%%%%%%%%%%%%%%%%%%%%%%%%%%%%%%%%%%%%%%%%%%%%%%
%%%%%%%%%%%%%%%%%%%%%%%%%%%%%%%%%%%%%%%%%%%%%%%%%%%%%%%%%%%%%%%%%%%%%%%%%%%%

Funded by the Deutsche Forschungsgemeinschaft 
(DFG, German Research Foundation)
through the Collaborative Research Center SFB~1242
%``Nonequilibrium dynamics of condensed matter in the time domain'' 
(Project-ID 278162697).
R.S.~has benefited from the activities of COST Action CA23115: 
Relativistic Quantum Information, funded  by COST 
(European Cooperation in Science and Technology) 
and acknowledges fruitful discussions with Roland Sauerbrey 
and Matthew Johnson as well as the kind hospitality at the 
Perimeter Institute. 
Research at Perimeter Institute is supported in part by the 
Government of Canada through the Department of Innovation, 
Science and Economic Development Canada and by the Province 
of Ontario through the Ministry of Colleges and Universities.
Numerical computations using Python and Matlab have been performed 
on the Rosi-Cluster in Dresden-Rossendorf. 
Symbolic calculations were performed using Wolfram Mathematica.

%\paragraph{Conflicts of Interest}
%The authors declare no conflict of interest.

%\paragraph{Data availability}
%The numerical data that support the findings of this article are
%openly available.

%\paragraph{AI Use Disclosure}
%During the preparation of this work, the authors used ChatGPT-5
%and Claude 5 to verify equation derivations, ChatGPT-6 to stylize
%the sketches in Figure 1, and Gemini 4 to aid literature search.

%%%%%%%%%%%%%%%%%%%%%%%%%%%%%%%%%%%%%%%%%%
%\vspace{-0.75cm}
\interlinepenalty=10000

\end{document}